\documentclass{aa}

\usepackage[varg]{txfonts}
\usepackage{amssymb}
\usepackage{amsmath}
\usepackage{graphicx}
\usepackage{enumerate}
\usepackage{subeqnarray}
\usepackage{cases}
\usepackage{mathrsfs,amssymb}
\usepackage[usenames]{color}
\usepackage{comment}
\usepackage{float}
\usepackage{mhchem}
\definecolor{xlinkcolor}{cmyk}{1,1,0,0}
\usepackage[
  bookmarks=true,         
  pdfnewwindow=true,     
  colorlinks=true,     
  linkcolor=xlinkcolor, 
  citecolor=xlinkcolor,   
  filecolor=xlinkcolor,  
  urlcolor=xlinkcolor, 
  final=true,
]{hyperref}

\begin{document}

\title{How do cosmic rays penetrate molecular clouds?}

\author{
A.~V.~Ivlev\inst{\ref{inst1}}\and D.~O.~Chernyshov\inst{\ref{inst2}}\and M.~Padovani\inst{\ref{inst3}}\and D.~Galli\inst{\ref{inst3}}\and A.~Bracco\inst{\ref{inst4},\ref{inst3},\ref{inst5}}\and K.~Silsbee\inst{\ref{inst6}}
}

\institute{
Max-Planck-Institut f\"ur extraterrestrische Physik, 85748 Garching, Germany\\\email{ivlev@mpe.mpg.de}\label{inst1}
\and
I.~E.~Tamm Theoretical Physics Division of P.~N.~Lebedev Institute of Physics, 119991 Moscow, Russia\label{inst2}
\and
INAF-Osservatorio Astrofisico di Arcetri, Largo E. Fermi 5, 50125 Firenze, Italy
\label{inst3}
\and
LUX, Observatoire de Paris, Université PSL, Sorbonne Université, CNRS, 75014 Paris, France
\label{inst4}
\and 
Laboratoire de Physique de l'Ecole Normale Sup\'erieure, ENS, Universit\'e PSL, CNRS, Sorbonne Universit\'e, Universit\'e de Paris, F-75005 Paris, France
\label{inst5}
\and 
Department of Physics, University of Texas at El Paso, El Paso, TX 79968, USA
\label{inst6}
}

\date{Received ... / Accepted ...}
       
\abstract{Low-energy cosmic rays (CRs) are the primary source of ionization and heating in dense gas, which makes it essential to understand how such particles penetrate molecular clouds. We analyze and compare the regime of free-streaming propagation, commonly used to describe continuous attenuation of CRs neglecting their scattering, and the recently developed theory of CR self-modulation, a phenomenon occurring due to efficient scattering of streaming particles off of the self-generated Alfven waves. We review the theoretical frameworks of the two models, present a summary of analytical formulas to compute the corresponding CR spectra in molecular clouds, and perform a detailed comparison of the spectra and of the resulting CR ionization rates. In conclusion, we identify characteristic signatures that could help us in discriminating between the two transport regimes in observations.}

\keywords{(ISM:) cosmic rays -- turbulence}

\titlerunning{How do cosmic rays penetrate...}
\authorrunning{Ivlev et al.}

\maketitle
\nolinenumbers

\section{Introduction}

Cosmic rays (CRs) are the primary source of gas ionization and heating in molecular clouds and pre-stellar cores. Hence, CRs control dynamical and chemical processes that accompany practically all initial stages of star formation \citep{McKee1989, Dalgarno2006, Keto2008, Glassgold2012}. The universal parameter which characterizes the strength of these processes is the CR ionization rate (CRIR). Depending on the shape of the interstellar energy spectrum of CR as well as on the gas column density, the main contribution to the CRIR value can come from different energies, typically limited by proton energies below $1-10$~GeV \citep{Padovani2018, Padovani2020}.

Recently there has been a major progress in measuring the CRIR of molecular hydrogen in diffuse molecular clouds: by combining observations of H$_3^+$ and H$_2$ column densities with 3D dust extinction maps \citep{Edenhofer2024}, the CRIR has been derived for sixteen individual clouds within 1~kpc from the Sun, with the mean value of $\approx5\times 10^{-17}$~s$^{-1}$ \citep{Obolentseva2024, Indriolo2026}. These results revealed significant regional variations throughout the local Milky Way, with the CRIR changing by a factor of five yet exhibiting statistically significant spatial clustering on scales of up to tens of pc. 

Furthermore, recent JWST observations have demonstrated the revolutionary potential of the ``direct H$_2$ method'' for CR studies: \citet{Bialy2026} successfully detected H$_2$ emission lines directly excited by CRs in the Barnard 68 prestellar core. Such observations enable unprecedented spatial resolution, which made it possible for the first time to derive the spatial distribution of the CRIR within the core \citep{Neufeld2026}. 

This remarkable progress in observations manifests emerging opportunities for theorists to derive more stringent constraints on the properties of low-energy CRs in different regions of the local ISM, and to better understand the mechanisms of their propagation in molecular clouds. 

The aim of this paper is to formulate the current theoretical understanding of how low-energy CRs  penetrate molecular clouds, and evaluate the expected distributions of the CRIR in the cloud interior. First, we introduce two major concepts of CR propagation in dense environments -- the free-streaming and self-modulation regimes (Sec.~\ref{Regimes} and \ref{concept}). Then, we review the theoretical frameworks developed for the two transport models and present a summary of analytical formulas to compute the corresponding CR spectra in molecular clouds (Sec.~\ref{Theory}), perform a detailed comparison of the spectra and of the resulting CRIR for the free-streaming and self-modulation regimes (Sec.~\ref{Comparison}), and finally summarize the results, identify characteristic signatures that could help us discriminate between the two regimes in observations, and point out broad implications of such measurements for understanding the physics of low-energy CRs in the local Galactic environment (Sec.~\ref{Conclusions}).

\subsection{Regimes of CR transport}
\label{Regimes}

Even for weak Galactic magnetic fields, gyroradii of (sub)relativistic protons are much smaller than 1 au. Therefore, inhomogeneities present in molecular clouds across the field are completely negligible for the dynamics of such CRs. One can safely adopt the concept of guiding center to describe their penetration into clouds along the local field lines. 

The most common approach to calculate the propagation of CRs in molecular clouds is the continuous slowing-down approximation \citep[CSDA, see e.g.,][]{Padovani2009, Padovani2020}. Particles are then assumed to propagate in the ``free-streaming'' regime (also known as `` ballistic''), i.e., random pitch-angle scattering on magnetic disturbances is considered to be negligible and their pitch angles are conserved. Continuous losses of propagating particles, thus their slowing-down, are determined by the gas column density integrated along the field line (and divided by the cosine of the pitch angle, to include the effect of spiral trajectories). 

Efficient pitch-angle scattering occurs due to interactions of CRs with transverse magnetic perturbations that have the resonant scale of the order of particle's gyroradius \citep{Kulsrud1969, kulsrud2005, ber90}. If the resulting mean free path of a particle due to the scattering is much smaller than the relevant spatial scale (e.g., of the density inhomogeneity in a cloud), the CR transport becomes diffusive. 

Resonant magnetic perturbations may be naturally generated by preexisting magnetohydrodynamic (MHD) turbulence cascading down to small scales. As discussed in \citet{Silsbee2019}, in this case we expect a stark enhancement in the attenuation of CRs penetrating a molecular cloud, and thus a steeper reduction of the CRIR with the column density compared to the free-streaming solution. On the other hand, the very possibility of efficient scattering of low-energy CRs by preexisting turbulence remains an open question. The turbulent cascade for that must operate much beyond the ambipolar diffusion scale at which Alfvén waves are expected to be damped \citep[see, e.g.,][]{Kulsrud1969, Mouschovias2011}. Furthermore, the resonant turbulence is carried by ions, whose density can be dramatically reduced in the cloud interior compared to the more diffuse regions \citep[see, e.g.,][]{Keto2008, Neufeld2017}.

Another source of small-scale MHD turbulence are CRs themselves: interstellar particles are able to excite resonant waves in diffuse gas surrounding dense molecular clouds while streaming into the clouds \citep{Skilling1976, Cesarsky1978, ivlev18, dogiel2018}. This phenomenon can lead to ``self-modulation'' of penetrating CRs: streaming particles are efficiently scattered off of the self-generated waves and, as a result, the CR spectrum in the cloud is strongly reduced compared to the ISM spectrum.

\subsection{Self-modulation concept}
\label{concept}

\begin{figure}
    \centering
    \includegraphics[width=.9\linewidth]{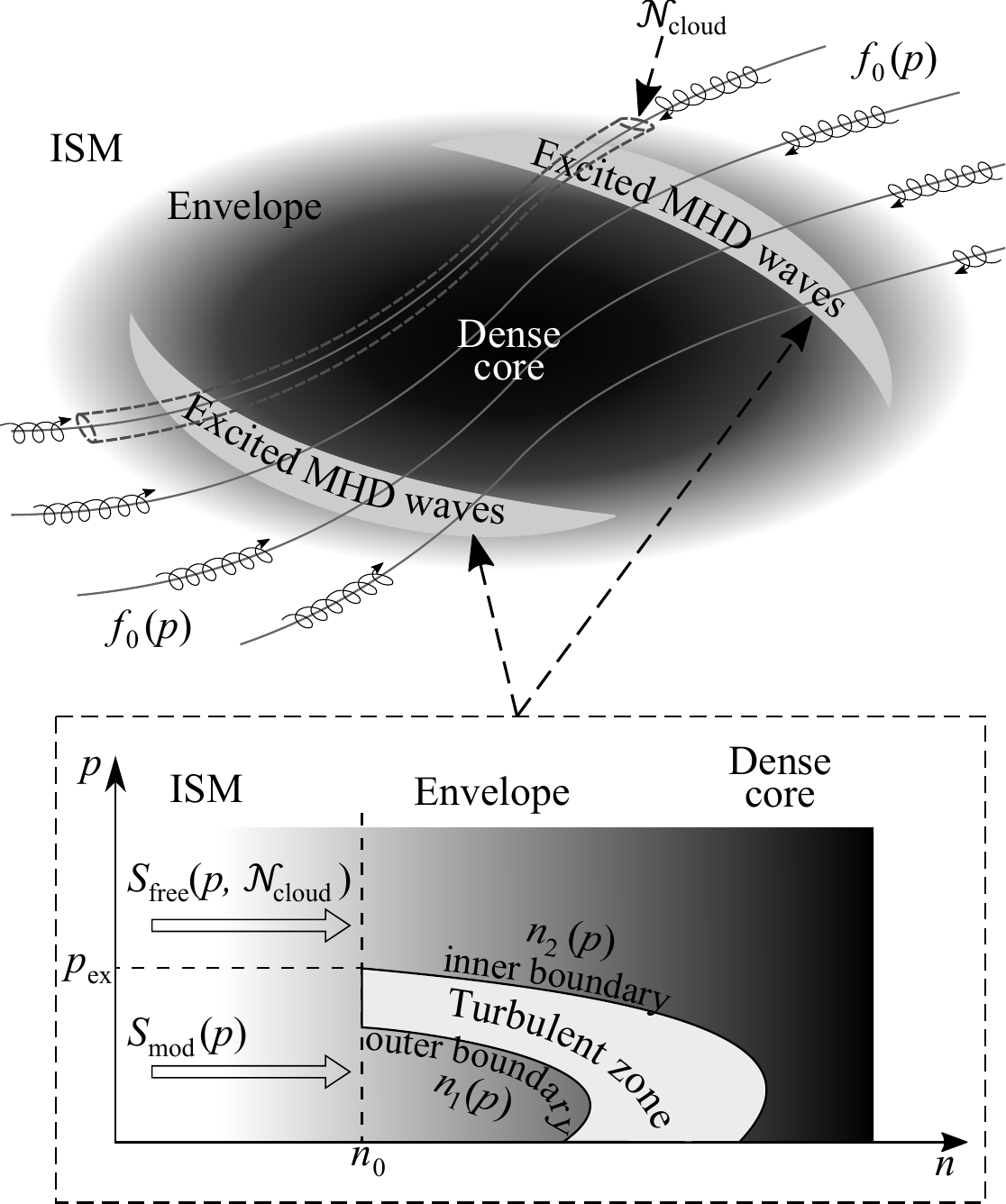}
    \caption{Concept of CR self-modulation (see Sec.~\ref{concept} for details). Assume that interstellar CRs with an isotropic momentum spectrum $f_0(p)$ stream freely along the local magnetic field lines in both directions. Attenuation of such particles in the cloud interior creates a net flux of CRs into the cloud, $S_{\rm free}(p,\mathcal{N}_{\rm cloud})$, determined by the total column density $\mathcal{N}_{\rm cloud}$ along a given field line (with $\mathcal{N}_{\rm cloud}$ generally different for different lines). Below a certain excitation threshold, $p<p_{\rm ex}(\mathcal{N}_{\rm cloud})$, this triggers the resonant streaming instability in the diffuse envelope surrounding the dense core, thus generating the turbulent zones and reducing the inward flux to a modulated value $S_{\rm mod}(p)$.}
    \label{fig:sketch}
\end{figure}

An overall concept of CR self-modulation, presented in detail in \citet{Chernyshov2024, Chernyshov2025}, is sketched in Fig.~\ref{fig:sketch}. Consider a molecular cloud with a dense sub-parsec core in the center, surrounded by a diffuse parsec-scale envelope. The total column density of the cloud along individual magnetic field lines, $\mathcal{N}_{\rm cloud}$, is completely dominated by the core. Interstellar CRs outside the cloud have an isotropic spectrum $f_0(p)$. Particles entering on either side of the cloud along the local field lines lose a certain fraction of their energy while crossing the core. This creates a net flux of free-streaming CRs directed into the cloud, $S_{\rm free}(p, \mathcal{N}_{\rm cloud})$. The flux velocity $S_{\rm free}/f_0$, an increasing function of $\mathcal{N}_{\rm cloud}$, may exceed the local velocity of Alfven waves -- which is the necessary condition for the resonant streaming instability \citep{Kulsrud1969}. If the excitation rate due to free-streaming CRs exceeds the wave damping rate, the locally generated turbulence starts scattering penetrating CRs, such that some particles are reflected back to the ISM. The flux is then reduced to a  modulated value $S_{\rm mod}(p)$, self-regulated by the condition that the wave excitation is exactly balanced by damping. 

As the damping rate is proportional to the local gas density which increases monotonically to the center, the wave excitation occurs on the outskirts of diffuse envelope, near the transition to the ISM. The ``turbulent zones'' -- the regions where the wave excitation takes place -- are localized within the outer and inner boundaries, $n_1(p)$ and $n_2(p)$, as depicted in the inset of Fig.~\ref{fig:sketch}. In momentum space, the turbulent zones are limited by the ``excitation threshold'', $p_{\rm ex}(\mathcal{N}_{\rm cloud})$, where $n_1(p)$ and $n_2(p)$ intersect. Also, waves can only be excited within the envelope, $n\geq n_0$, since the damping rate is too high in the warm neutral ISM.

The presence of self-regulated turbulent zones is the principal element of self-modulation, distinguishing it from the free-streaming regime. These ``scattering shields'' are generated only if $\mathcal{N}_{\rm cloud}$ exceeds a certain threshold. Hence, interstellar CRs crossing a cloud through relatively diffuse regions still propagate without scattering, and their attenuated spectrum in the cloud is computed from the CSDA for a given interstellar spectrum $f_0(p)$. Otherwise, most of CRs attempting to penetrate denser regions are scattered back from the turbulent zones, and the spectrum of particles that reached the inner boundary of the zone is sharply reduced to $f_{\rm mod}(p, \mathcal{N}_{\rm cloud})$. Such ``self-modulated'' CRs propagate further in the free-streaming regime, and their attenuation in the cloud is computed from the CSDA by replacing $f_0$ with $f_{\rm mod}$.

\section{Theory}
\label{Theory}

In this section we review theoretical frameworks that have been developed for the models of CR transport in the free-streaming and self-modulation regimes, presenting the corresponding general expressions for the CR spectrum in a molecular cloud. The commonly used free-streaming model is briefly summarized in Sec.~\ref{CSDA}. In Sec.~\ref{SM} we derive the excitation threshold $p_{\rm ex}$, defining the momentum domain $p<p_{\rm ex}$ below which the self-modulation sets in (see Fig.~\ref{fig:sketch}) and the results of the two models become distinctly different; furthermore, in Sec.~\ref{loss_effect} we introduce the ``loss threshold'' $p_{\rm loss}$ below which ionization losses start playing an essential role in the self-modulated regime. In Sec.~\ref{Role}, we discuss the critical impact of strong magnetic fields in the interior of molecular clouds on the results of self-modulation model. Analytical formulas to compute CR spectra from the two models are summarized in Sec.~\ref{Recipe}.

We consider the CR distribution function (spectrum) in the momentum space, $f(p,z,\mu)$, where $z$ is the coordinate along the magnetic field line and $\mu\equiv \cos\theta$ is the cosine of pitch angle between $p$ and $z$. The spectrum is normalized such that the total number density of CRs is $\int \bar f(p,z)\,dp$, where 
\begin{equation}
    \bar f(p,z)=\frac12\int_{-1}^1f(p,z,\mu)\,d\mu\,,
    \label{fbar}
\end{equation}
denotes the pitch-angle average. We remind that $f$ is related to the kinetic energy distribution $f_E$ via the identity $f=v f_E\equiv 4\pi j$, where $v(E)$ is the physical velocity and $j(E,z,\mu)$ is a conventional notation for the spectrum in energy space; the latter is also referred to as the ``differential flux'', with the analogously defined pitch-angle average, $\bar j(E,z)=\frac12\int_{-1}^1j(E,z,\mu)\,d\mu$ \citep[see][]{Padovani2018, Ivlev2021}.

\subsection{Free-streaming spectrum}
\label{CSDA}

The kinetic equation for the free-streaming regime is:
\begin{equation}
\mu v\frac{\partial f}{\partial z} - n\frac{\partial}{\partial p}\left(Lf\right)  +n\sigma vf= 0\,,
\label{eq:transport}
\end{equation}
where $L(p)$ is the energy loss function per unit column density, describing continuous ionization losses in the CSDA \citep[see][]{Padovani2009, Padovani2024}, and $\sigma(p)$ is the cross section of catastrophic processes associated with the pion production in proton-proton collisions \citep[see, e.g.,][and references therein]{Strong1998}. The CR spectrum is generally a function of $\mu$. As pitch-angle scattering is neglected in the free-streaming regime, $\mu$ is conserved. Here we assume the magnetic field to be uniform, and discuss the field inhomogeneity effects in Sec.~\ref{Role}.

Equation~(\ref{eq:transport}) can be readily solved by the method of characteristics. The solution is determined by the gas column density along the field line, 
\begin{equation}
    \mathcal{N}(z)=\int_{z_{\rm ISM}}^z n\,dz\,,
\end{equation}
where $z_{\rm ISM}$ is a border to the ISM (whose actual position is unimportant as the integral is dominated by inner cloud regions). For a given spectrum $f_0(p)$ of interstellar CRs entering a cloud with $\mu>0$, the free-streaming solution is
\begin{equation}
    f_{\rm free}(p,\mathcal{N}/\mu) = \frac{L(p_{\rm ini})f_0(p_{\rm ini})}{L(p)} \exp(-\sigma\mathcal{N}/\mu) \,,
    \label{eq:ffree}
\end{equation}
where $p_{\rm ini}(p, \mathcal{N}/\mu)$ is the ``initial'' momentum related to $p$ via the characteristic equation
\begin{equation}
    \int_p^{p_{\rm ini}} \frac{v}{L}\,dp'=\frac{\mathcal{N}}{\mu}  \,.
    \label{eq:relation}
\end{equation}
In writing Eq.~(\ref{eq:ffree}), we take into account that catastrophic losses start dominating in Eq.~(\ref{eq:transport}) for energies over $\sim1$~GeV \citep[see, e.g., Fig.~1 in][]{Padovani2018}, where $\sigma$ is already practically independent of $p$ \citep[see, e.g.,][]{Kafexhiu2014}.

To compute the CRIR, we need the solution averaged over pitch angles. Since only a half of isotropic interstellar CRs propagate into a cloud from each side, from Eq.~(\ref{fbar}) we obtain the following averaged spectrum of attenuated CRs inside the cloud of the total column $\mathcal{N}_{\rm cloud}$:
\begin{equation}
\begin{split}
     \bar f_{\rm free}(p,\mathcal{N})&=\frac12\int_0^1f_{\rm free}(p,\mathcal{N}/\mu)\,d\mu \\
    &+\frac12\int_0^1f_{\rm free}(p,[\mathcal{N}_{\rm cloud}-\mathcal{N}]/\mu)\,d\mu\,.
\end{split}
\label{eq:<ffree>}
\end{equation}
Taking into account the identity $v\,dp\equiv dE$, we note that the energy spectra $j_{\rm free}(E, \mathcal{N}/\mu)$ and $\bar j_{\rm free}(E, \mathcal{N})$ are simply obtained from Eqs.~(\ref{eq:ffree})--(\ref{eq:<ffree>}) by replacing $f_0$ with $4\pi j_0$ and $p$ with $E$. 

\subsection{Self-modulated spectrum}
\label{SM}

If the energy of CRs entering a molecular cloud is too high they do not excite MHD waves. This is because their flux is too small and the streaming instability is suppressed by collisional wave damping. Such CRs propagate in the free-streaming regime, and for relativistic energies and typical cloud columns of $\mathcal{N}_{\rm cloud}\lesssim 10^{23}$~cm$^{-2}$ their attenuation is weak. Considering interstellar CRs with $\mu>0$, we then readily infer from Eq.~(\ref{eq:transport}): 
\begin{equation}
    \mu v(f_{\rm att}-f_0)\approx \mathcal{N}_{\rm cloud}\left(\frac{\partial(Lf_0)}{\partial p}-\sigma vf_0\right)\,,
    \label{eq:Sfree0}
\end{equation}
where $f_{\rm att}$ is the attenuated spectrum leaving the cloud from the other side. Keeping in mind the implemented normalization of the spectrum, we note that $\int_0^1\mu v(f_0-f_{\rm att})\,d\mu$ is twice the definition of the net inward flux, while $\int_0^1f_0\,d\mu =\bar f_0\,$. Hence, integrating Eq.~(\ref{eq:Sfree0}) over $\mu$ we obtain 
\begin{equation}
     S_{\rm free}(p,\mathcal{N}_{\rm cloud})=\frac12\mathcal{N}_{\rm cloud}\left(\sigma v \bar f_0-\frac{d(L\bar f_0)}{d p}\right)\,,
\label{eq:Sfree}
\end{equation}
for the free-streaming flux of interstellar CRs entering the cloud. Given that the spectrum of interstellar CRs is assumed isotropic, $\bar f_0=f_0$, the bar symbol for it is omitted below.

At lower energies, the transport of CRs is controlled by their strong pitch-angle scattering off of the self-excited waves (making the spectrum quasi-isotropic, such that $\bar f\approx f$). Consequently, only a small fraction of interstellar CRs is able to diffuse through the turbulent zone and reach the cloud interior. Within the turbulent zone, the inward flux of modulated CRs is a superposition of the advection and the diffusion components, 
\begin{equation}
    S_{\rm mod}(p,z)=v_{{\rm A},i}f+S_D\,.
    \label{eq:Smod0}
\end{equation}
The advection velocity is equal to the velocity of excited Alfven waves propagating toward the center, $v_{{\rm A},i}(z)=B/\sqrt{4\pi m_i \xi_i n}\,$. The latter corresponds to the decoupled ion-neutral regime, and is determined by the magnetic field strength $B$ and the local gas density $n(z)$ in the envelope, as well as by the mass $m_i$ of the dominant ions with the abundance $\xi_i$. The diffusion component, henceforth denoted by $S_D(p,z)$, is directly obtained from the excitation-damping balance \citep{ivlev18, Chernyshov2024}, $\gamma_{\rm CR}=\nu_{in}$, owing the fact that the excitation rate $\gamma_{\rm CR}$ is proportional to $S_D$,
\begin{equation}
\gamma_{\rm CR} \simeq  \frac{\pi^2ev_{{\rm A},i}}{Bc} pS_D\,.
\label{eq:value_of_gamma}
\end{equation}
The rate of wave damping, $\nu_{in}$, is equal to one half of the momentum transfer rate for ion-neutral collisions,
\begin{equation}
\nu_{in} = \frac12\frac{m_nn}{m_n+m_i}\langle\sigma_{in} v\rangle\equiv \nu_0\,\frac{n}{n_0} \,,
\label{eq:nu}
\end{equation}
where $\langle\sigma_{in} v\rangle$ is the corresponding momentum-transfer rate coefficient \citep{DraineBook2011}. This yields the following expression for the diffusion component of the flux:
\begin{equation}
S_D(p,z)= \frac{Bc\nu_{in}}{\pi^2ev_{{\rm A},i}p}\,, 
\label{eq:Sd}
\end{equation}
which does not depend on $f$ and is a universal function $\propto n^{3/2}/p$. Since the gas density $n(z)$ is a monotonically increasing function and is the only parameter depending on $z$ explicitly, it plays the role of universal coordinate for the turbulent zone (as depicted in Fig.~\ref{fig:sketch}).

The kinetic equation applicable within the turbulent zone is obtained from Eq.~(\ref{eq:transport}) by replacing the first term with $\partial S_{\rm mod}/\partial z$. In \citet{Chernyshov2024} we showed that losses in the turbulent zone can be safely neglected for relativistic CRs, and therefore $S_{\rm mod}(p)$ is conserved for such particles. Unlike the free-streaming flux, the value of $S_{\rm mod}$ is set at the outer boundary of the turbulent zone, $n_1$. The latter is determined by the minimum of the two characteristic gas densities,
\begin{equation}
    n_1(p) = \max\left\{n_0,\, n_{\rm cr}(p)\right\}\,.
    \label{eq:n1}
\end{equation}
The first one, $n_0$, defines a border to the ISM. As discussed in \citet{Chernyshov2024}, the border is set at a local minimum of $\nu_{in}$, which is associated with a transition between different dominant ions in the envelope (C$^+$, CNM) and the ISM (H$^+$, WNM), such that penetrating CRs are only able to excite waves at $n\geq n_0$. The second one,
\begin{equation}
n_{\rm cr}(p) = \sqrt{\frac{\pi pf_0(p)n_0}{12\xi_i} \frac{\Omega_i}{\nu_0}} \,,
\label{eq:ncr}
\end{equation}
(where $\Omega_i=eB/m_ic$ is the cyclotron frequency of dominant ions) is the gas density where the excitation condition $\partial f/\partial z\leq0$ is met for a given ISM spectrum. To derive $n_{\rm cr}$, we differentiate Eq.~(\ref{eq:Smod0}) over $z$, keeping in mind that $S_{\rm mod}$ is conserved, and substitute $f=f_0$ and $\partial f/\partial z=0$. This yields $v_{{\rm A},i}(n_{\rm cr})f_0=3S_D(n_{\rm cr})$, from which Eq.~(\ref{eq:ncr}) follows. Using this relation along with the scaling relations $v_{{\rm A},i}\propto n^{-1/2}$ and $S_D\propto n^{3/2}$ in Eq.~(\ref{eq:Smod0}), we obtain the following expression for the flux of modulated CRs: 
\begin{eqnarray}
    S_{\rm mod}(p)=\left[1+3\left(\frac{n_{\rm cr}}{n_1}\right)^2\right]S_{D}(n_1)\,.
    \label{eq:Smod}
\end{eqnarray}

We see that the solution critically depends on the intensity of interstellar CRs. If $pf_0(p)$ is sufficiently high, the outer boundary of the turbulent zone in Eq.~(\ref{eq:n1}) is determined by $n_1=n_{\rm cr}(p)\propto \sqrt{pf_0(p)}$. As $f_0(p)$ is expected to decrease faster than $p^{-1}$ at higher energies, $n_{\rm cr}(p)$ decreases with $p$; if it hits the border of the cloud envelope, the turbulent zone for larger $p$ starts at $n_1=n_0$, as sketched in Fig.~\ref{fig:sketch}.

The transition between the free-streaming solution at higher energies, and self-modulated solution at lower energies occurs at the excitation threshold $p=p_{\rm ex}$, which is determined from the condition 
\begin{equation}
p_{\rm ex}(\mathcal{N}_{\rm cloud}):\quad S_{\rm mod}(p)=S_{\rm free}(p,\mathcal{N}_{\rm cloud})\,.    
\label{pex}
\end{equation}
For molecular clouds with $\mathcal{N}_{\rm cloud}\gtrsim 3\times10^{21}$~cm$^{-2}$, the solution yields $p_{\rm ex}c\gtrsim1$~GeV for fiducial values of the model parameters (see Sec.~\ref{Recipe}). Catastrophic losses at such energies dominate in Eq.~(\ref{eq:Sfree}), which allows us to obtain simple scaling relations for $p_{\rm ex}$. Substituting Eq.~(\ref{eq:Smod}) in Eq.~(\ref{pex}), we derive $pf_0(p)|_{p_{\rm ex}}\propto B^3/\mathcal{N}_{\rm cloud}^4$ if Eq.~(\ref{eq:n1}) yields $n_1(p)=n_{\rm cr}(p)$ for $p=p_{\rm ex}$; otherwise, if $n_1(p_{\rm ex})=n_0$, we have $pf_0(p)|_{p_{\rm ex}}\propto n_0^{3/2}/\mathcal{N}_{\rm cloud}$. Hence, as long as the turbulent zone is excited at $n_1=n_{\rm cr}(p)$, we have $p_{\rm ex}$ relatively steeply increasing with $\mathcal{N}_{\rm cloud}$ and decreasing with $B$ (again, for $pf_0(p)$ being a decreasing function at high energies).

The flux of interstellar CRs into the cloud, valid for all energies (as long as losses are negligible, see Sec.~\ref{loss_effect} below), is given by the following expression:
\begin{equation}
    S(p,\mathcal{N}_{\rm cloud})=\min\{S_{\rm mod}(p),\,S_{\rm free}(p,\mathcal{N}_{\rm cloud})\}\,.
\label{eq:S1}
\end{equation}
The self-modulated spectrum $f_{\rm mod}(p,\mathcal{N}_{\rm cloud})$ -- i.e., the spectrum at the inner boundary $n_2$ of the turbulent zone -- can now be easily derived by implementing Eq.~(\ref{eq:Sfree}). Since $S_{\rm mod}$ is set at the outer boundary and is conserved across the zone, the problem is inverted for $p\leq p_{\rm ex}$: instead of computing $S_{\rm free}$ for a given $f_0$, now we replace $S_{\rm free}$ with $S_{\rm mod}=S$ and obtain $f_{\rm mod}$ as the solution of the resulting differential equation,
\begin{equation}
    f_{\rm mod}(p,\mathcal{N}_{\rm cloud})=\frac2{\mathcal{N}_{\rm cloud}L(p)}\int_p^\infty S(p',\mathcal{N}_{\rm cloud})e^{-\chi(p,p')}dp'\,,
\label{fmod}
\end{equation}
where 
\begin{equation}
    \chi(p,p')=\int_p^{p'}\frac{\sigma v}{L}dp''\,,
\label{fmod2}
\end{equation}
is a function characterizing the relative contribution of catastrophic losses. For $p>p_{\rm ex}$, the solution is identically reduced to $f_0(p)$.

\subsubsection{Turbulent zone}
\label{zone}

The spectrum of CRs for a given $p<p_{\rm ex}$ decreases monotonically in the range of densities $n_1\leq n\leq n_2$: from the interstellar value $f_0$ at the outer boundary of the turbulent zone, Eq~(\ref{eq:n1}), to the self-modulated spectrum $f_{\rm mod}$ at the inner boundary. The spectrum $f_{\rm zone}$ inside the turbulent zone as well as the position of the inner boundary $n_2$ are derived from the flux conservation: $(v_{{\rm A},i}f_0+S_D)|_{n_1}=(v_{{\rm A},i}f_{\rm zone}+S_D)|_{n}\,$. Employing the relations used to derive Eq.~(\ref{eq:Smod}), we have
\begin{equation}
    \frac{f_{\rm zone}(p,n)}{f_0(p)}= \left[1+\frac13\left(\frac{n_1}{n_{\rm cr}}\right)^2\right] \sqrt{\frac{n}{n_1}}-\frac13\left(\frac{n}{n_{\rm cr}}\right)^2\,.
    \label{zone1}
\end{equation}
The inner boundary $n_2$, which is generally a function of $p$ and $\mathcal{N}_{\rm cloud}$, is obtained from a solution of the  polynomial equation,
\begin{equation}
    x^4-\left[1+3\left(\frac{n_{\rm cr}}{n_1}\right)^2\right]x+3\left(\frac{n_{\rm cr}}{n_1}\right)^2\frac{f_{\rm mod}}{f_0}=0\,,
    \label{zone2}
\end{equation}
where $x\equiv \sqrt{n_2/n_1}>1$. It is easy to show that $f_{\rm zone}<f_0$ for $n>n_1$ in Eq.~(\ref{zone1}), while Eq.~(\ref{zone2}) has only one solution $n_2>n_1$. Since $n_{\rm cr}/n_1\leq1$ according to Eq~(\ref{eq:n1}), the maximum width of the turbulent zone is set by $n_2/n_1 =4^{2/3}\approx 2.5$, corresponding to the limit $f_{\rm mod}/f_0\to 0$ in Eq.~(\ref{zone2}). This shows that the CR spectrum can be sharply reduced across the turbulent zone in case of a strong modulation.

We stress that the use of diffusion approximation is always well justified within the turbulent zone. According to Eq.~(28) in \citet{Chernyshov2024}, the resulting mean free path $\ell$ of CR particles due to their scattering on self-excited waves can be estimated as
\begin{equation}
   \ell \sim \frac{v_{{\rm A},i}}{v}\frac{n}{dn/dz}\,,
\end{equation}
which is much smaller than $n/(dn/dz)$, the characteristic width of the turbulent zone: e.g., $\ell\sim10^{-3}\,n/(dn/dz)$ for GeV protons and fiducial model parameters from Sec.~\ref{Recipe}.

Furthermore, the outer boundary $n_1$ of the turbulent zone does not depend on $\mathcal{N}_{\rm cloud}$ and is typically located at $n_1\sim1-10$~cm$^{-3}$, near the border of diffuse envelope to the ISM \citep[see][]{Chernyshov2024, Chernyshov2025}, while $n_2/n_1\leq2.5$. Therefore, the outer regions of the envelope enclosing the turbulent zones have a negligible contribution to the total column of clouds with $\mathcal{N}_{\rm cloud}\gg 10^{21}$~cm$^{-2}$. Simultaneously, this implies that the turbulent zones are generated on the envelope's outskirts dominated by photoionization of carbon; we point out, however, that the use of available photodissociation region models \citep{LePetit2006, Rolling2007, Bisbas2012} would be desirable for a more detailed analysis of the turbulent zones.

\subsubsection{Effect of losses in the turbulent zone}
\label{loss_effect}

According to \citet{Chernyshov2025}, ionization losses become essential in the turbulent zone at energies below a certain loss threshold, $p\lesssim p_{\rm loss}$, as approximately determined by Eq.~(44) therein. An accurate expression for $S_{\rm mod}(p)$ in this loss-dominated energy domain is given by the solution discussed in Sec.~II of \citet{Chernyshov2025}. 

For our purposes, we determine the functional form of $S_{\rm mod}(p)$ for $p\ll p_{\rm loss}$ from the following simple consideration. At lower energies, the term representing continuous losses dominates the CR transport in the turbulent zone, which leads to the approximate solution $f_{\rm mod}(p)\propto 1/L(p)$. The flux can be identically written as the product $uf_{\rm mod}$ with the flux velocity $u(p)\propto L(p)/p$ in the cloud interior, as follows from the generic form of Eq.~(\ref{eq:Sfree}). From this we obtain $S_{\rm mod}(p)\propto 1/p$, and therefore the modulated flux for $p\ll p_{\rm loss}$ can be simply approximated by $S_{\rm mod}(p_{\rm loss})(p_{\rm loss}/p)$.

\subsection{Role of inhomogeneous magnetic field in the cloud interior}
\label{Role}

Observations show a substantial increase of the magnetic field strength in dense molecular clouds, occurring for $\mathcal{N}_{\rm cloud}\gtrsim 10^{22}$~cm$^{-2}$ \citep{Crutcher2012, Crutcher2019}. Nevertheless, one can reasonably neglect this effect when computing penetration of free-streaming CRs into a cloud. The reason why the propagated local spectrum remains practically unaffected by the field increase is that the magnetic mirroring -- accompanied by backward reflection of penetrating CRs due to increase of their pitch angles, is compensated by the magnetic focusing -- associated with the convergence of field lines.\footnote{The CR density is predicted to reduce within ``magnetic pockets'' \citep{KaplanBook1970, Silsbee2018} --  local minima of the magnetic field that may be present in dense regions of molecular clouds.} This conclusion follows from the Liouville theorem, and therefore the mirroring and focusing compensate each other as long as losses are insignificant. Remarkably, even if losses become dominant, the results for the CRIR typically vary by less than 50\% \citep{Silsbee2018}.

Besides, inhomogeneity of the magnetic field in dense regions of a cloud does not directly affect self-modulation of CRs. This is because the wave excitation occurs in outer regions of diffuse envelopes, where the field strength is practically constant and equal to the assumed ISM value $B_0$. At the same time, the excitation threshold for the turbulent zone is determined by the net flux of free-streaming (high-energy) CRs, $S_{\rm free}$, driven by their attenuation in the cloud interior. In deriving Eqs.~(\ref{eq:Sfree0}) and (\ref{eq:Sfree}), we assume that CRs are attenuated while crossing the entire cloud of the column $\mathcal{N}_{\rm cloud}$. 

In fact, there are two reasons why Eqs.~(\ref{eq:Sfree0}) and (\ref{eq:Sfree}) become inaccurate for clouds with inhomogeneous field: 
\begin{itemize}
    \item For a constant magnetic field, the actual column traversed by CR particles with a given initial pitch angle is $\mathcal{N}_{\rm cloud}/\mu$; since their contribution to $S_{\rm free}$ is multiplied by $\mu$, the result is proportional to $\mathcal{N}_{\rm cloud}$ for all pitch angles. However, for the magnetic field increasing to the center, the pitch angle increases too. If such particles are not mirrored, their effective attenuation column exceeds $\mathcal{N}_{\rm cloud}$.
    \item CRs with initial pitch angles larger than a certain threshold, set by the peak value $B_{\rm peak}$ along the field line, are mirrored back before they reach the peak. Therefore, such particles are not able to cross the whole cloud, and their attenuation is determined by a column traversed along the mirrored trajectories.
\end{itemize}
In Appendix~\ref{app1} we compute $S_{\rm free}$ with taking into account these effects, and derive the effective value $\mathcal{N}_{\rm eff}$ of the cloud column to be used in Eqs.~(\ref{eq:Sfree}) and (\ref{fmod}) instead of $\mathcal{N}_{\rm cloud}$, showing that the effective cloud column never exceeds $\mathcal{N}_{\rm cloud}$. It is important to emphasize that direct mapping of the magnetic field strength within individual cores remains beyond current observational capabilities. Considerable efforts have been devoted to this objective \citep[see, e.g.,][]{Crutcher2009, Crutcher2010b}. However, several physical and observational effects must be taken into account, as they may compromise the reliability of the inferred field strengths or render their interpretation ambiguous \citep{Mouschovias2009,Mouschovias2010}. Therefore, one has to rely on statistical evidence of the field variations with column density derived from a variety of sources \citep{Crutcher2012, Crutcher2019}.

\subsection{Summary of calculating CR spectra in molecular clouds}
\label{Recipe}

The attenuated spectrum of free-streaming CRs, averaged over pitch angles, is derived from the exact analytical solution, Eqs.~(\ref{eq:ffree})--(\ref{eq:<ffree>}). 

Propagation of self-modulated CRs after they leave the turbulent zone occurs in the free-streaming regime. Therefore, their subsequent attenuation in the cloud interior is also described by Eqs.~(\ref{eq:ffree})--(\ref{eq:<ffree>}) where the ISM spectrum $f_0(p)$ should be replaced with $f_{\rm mod}(p,\mathcal{N}_{\rm cloud})$ from Eq.~(\ref{fmod}). We use the approximate analytical form for the modulated flux $S_{\rm mod}(p)$, given by exact Eq.~(\ref{eq:Smod}) for $p_{\rm loss}\leq p\leq p_{\rm ex}$, and set to $S_{\rm mod}(p_{\rm loss})(p_{\rm loss}/p)$ for $p< p_{\rm loss}$. The excitation threshold $p_{\rm ex}(\mathcal{N}_{\rm cloud})$ is determined from Eq.~(\ref{pex}), where the free-streaming flux $S_{\rm free}(p, \mathcal{N}_{\rm cloud})$ is given by Eq.~(\ref{eq:Sfree}). The loss threshold $p_{\rm loss}$ is derived from Eq.~(44) of \citet{Chernyshov2025}, where the loss function for sub-relativistic protons is approximated by 
\begin{equation}
    L(p)\approx7.4\times10^{-18}(pc)_{\rm GeV}^{-1.64}~{\rm eV~cm}^2\,,
    \label{L}
\end{equation}
accurate within 10\% for 0.015~GeV~$\lesssim pc \lesssim$~0.7~GeV \citep{Silsbee2019}. Assuming atomic hydrogen and carbon ions for the wave damping rate, we obtain the following condition for $p_{\rm loss}$:
\begin{equation}
    p_{\rm loss}:\quad pf_0(p)~[{\rm cm}^{-3}]=1.24\times10^{-7}B_{\rm 6\mu G}^{1/3}\Lambda_{\rm 5pc}^{-4/3}(pc)_{\rm GeV}^{3.52}\,,
    \label{ploss}
\end{equation}
where $\Lambda$ is the length scale of density inhomogeneity in diffuse envelopes. For the effective value of the cloud column, we utilize the dependence $\mathcal{N}_{\rm eff}(\mathcal{N}_{\rm cloud})$ given by Eq.~(\ref{Neff3}).

For numerical results and examples presented below, we assume the following fiducial values of the model parameters:  
\begin{table}[H]
    \centering
    \begin{tabular}{lcl}    
    \hline
        Length scale of density inhomogeneity: & $\Lambda$ & = 5~pc \\
        Magnetic field strength: & $B$ & = 6~$\mu$G  \\
        Mass of the dominant ions (C$^+$): & $m_i$ & = $12m_p$ \\
        Abundance of the dominant ions: & $\xi_i$ & = $1.5\times 10^{-4}$ \\
        Density at the envelope border: & $n_0$ & = 1~cm$^{-3}$ \\
        Wave damping rate at $n=n_0$: & $\nu_0$ & = $9\times 10^{-11}$~s$^{-1}$  \\ 
    \hline
    \end{tabular}
    \label{tab:params}
\end{table}
\noindent The value of $\Lambda$ is chosen based on a typical slope of density variations inferred from the 3D dust extinction maps \citep{Edenhofer2024}; $n_0$ is the approximate value of gas density where phase transition between the CNM and the WNM occurs \citep{DraineBook2011}; $\nu_0$ is computed from Eq.~(\ref{eq:nu}) assuming $\langle\sigma_{in} v\rangle\approx 2.4\times10^{-9}$~cm$^3$~s$^{-1}$ \citep{DraineBook2011} for atomic hydrogen and carbon ions.

\section{Comparison of the free-streaming and self-modulated regimes}
\label{Comparison}

We assume the ISM spectra of CR protons to have the following generic form: 
\begin{equation}
    f_0(p)=4\pi C\frac{p^{-2.8+\alpha}}{(p+p_{\rm br})^\alpha}~{\rm cm}^{-2}~{\rm s}^{-1}~{\rm eV}^{-1}\,,
\end{equation}
with momentum $p$ in units of ${\rm eV}/c$ and the scale factor $C=1.35\times10^{-13}~({\rm eV}/c)^{1.8}~{\rm cm}^{-3}~{\rm sr}^{-1}$ selected such that for $p\gg p_{\rm br}$ all spectra converge to the AMS-02 proton spectrum \citep{Aguilar2021}, while the low-energy slope is set by a tunable spectral index $\alpha$. 

\begin{figure}
    \centering
    \includegraphics[width=\linewidth]{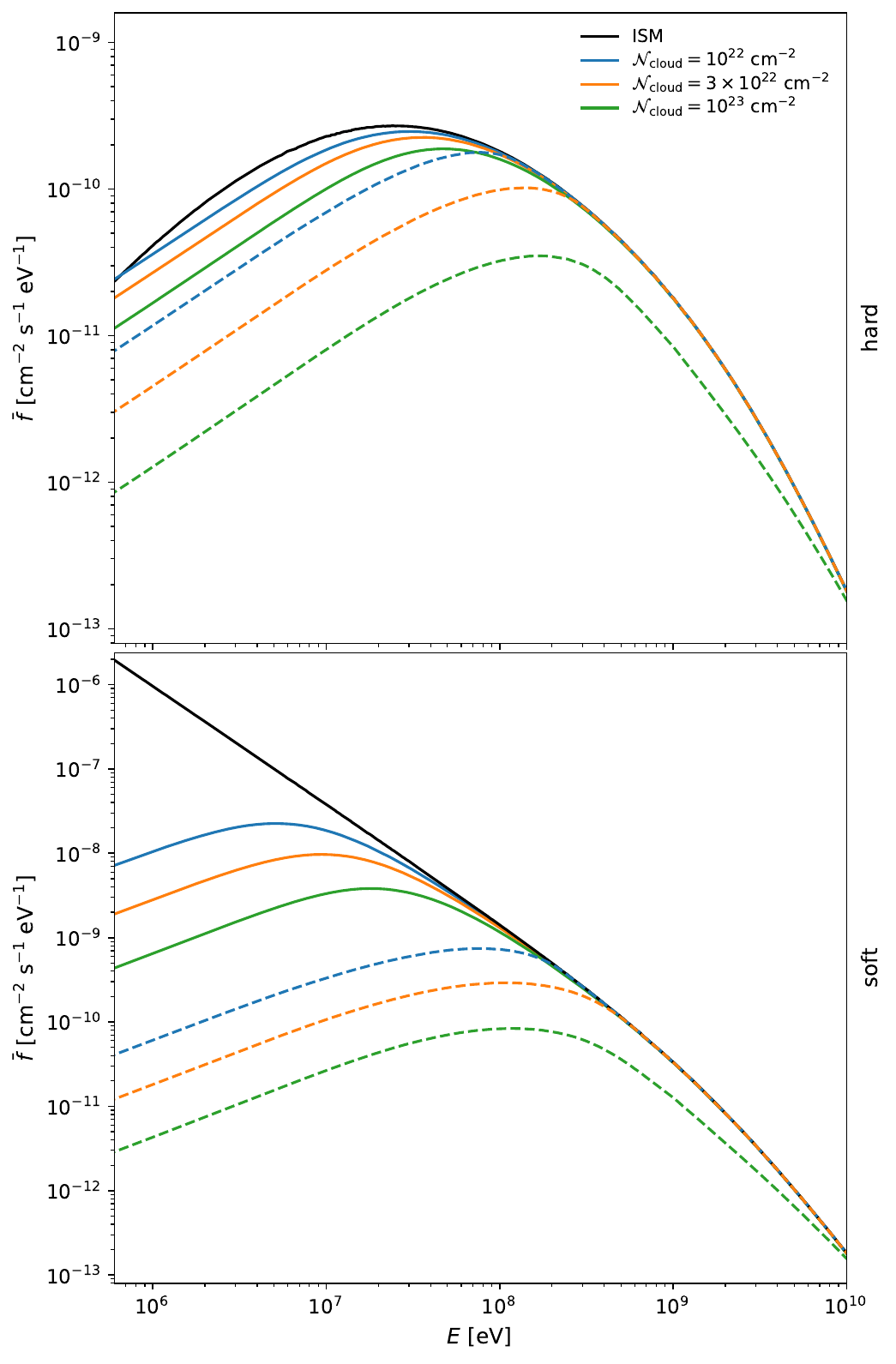}
    \caption{Spectra of CR protons in a molecular cloud for the three values of the total column density $\mathcal{N}_{\rm cloud}$ (listed in the legend). The colored curves show the corresponding spectra in the cloud center for the free-streaming (solid curves) and self-modulated (dashed curves) regimes of propagation, computed according to Sec.~\ref{Recipe}. The two panels display results for two limiting models of the ISM spectrum, referred to as ``hard'' and ``soft'' and depicted by the black solid curves (see Sec.~\ref{Comparison} for details). It is worth reiterating that the shape of self-modulated spectra (forming at the inner boundaries of the turbulent zones sketched in Fig.~\ref{fig:sketch}) remain largely unchanged along the magnetic field lines in the cloud interior (see Sec.~\ref{CRIR}). On the contrary, the free-streaming spectra change continuously when moving along the field lines from the ISM to the center. }
    \label{fig:spectra}
\end{figure}

The black solid curves in Fig.~\ref{fig:spectra} represent two assumed limiting models of the ISM spectrum. The upper panel shows the Voyager proton spectrum \citep{Cummings2016, Stone2019} approximated by a power-law momentum dependence with $\alpha=6.9$ and the power-law break at $p_{\rm br}c=1.5\times 10^{8}~{\rm eV}$ (``hard spectrum''). This provides an excellent fit to the Voyager data; even though it leads to unreasonably hard spectrum at energies below $\sim 1$~MeV, this low-energy part is attenuated at column densities well below $10^{21}$~cm$^{-2}$ \citep[see Fig.~2 in][]{Padovani2018} and therefore is irrelevant for molecular clouds. The lower panel shows the opposite limit of a single power-law spectrum coinciding with the AMS-02 data at higher energies ($\alpha=0$, ``soft spectrum''). The latter can be considered as the upper extreme bound for the density of low-energy CRs in the local ISM, assuming the high-energy part is largely constrained.\footnote{Measurements of the gamma-ray emission from nearby molecular clouds \citep{Baghmanyan2020, Jiang2025} indicate that the spectrum of $\sim10-100$~GeV protons may deviate from the AMS-02 data by up to a factor of two.} For convenience we plot the results versus the kinetic energy, related to the momentum via
\begin{equation}
    p(E)=c^{-1}\sqrt{(E+2m_pc^2)E}\,.
    \label{p(E)}
\end{equation}

We point out that this paper is focused on the analysis of CR protons as well as He nuclei (see below in Sec.~\ref{CRIR} and Appendix~\ref{app2}). CR electrons are not considered, as their contribution  to the CRIR turns out to be negligible: this conclusion is made for the assumed Voyager spectrum of interstellar electrons \citep{Cummings2016,Stone2019}, which is extrapolated below $\approx3$~MeV by a power-law momentum dependence. Such physically motivated extrapolation -- unlike our earlier models \citep{Ivlev2015, Padovani2018} assuming a power-law energy extrapolation -- leads to a significant suppression of sub-relativistic electrons, making their contribution small even compared to the hard spectrum of protons.

\subsection{Spectra in molecular clouds}
\label{spectra}

In Fig.~\ref{fig:spectra} we illustrate spectra of CR protons for the two propagation regimes, computed in the center of a molecular cloud for three characteristic values of $\mathcal{N}_{\rm cloud}$. The reduction relative to the ISM spectrum is generally much stronger in the self-modulated case. For the hard ISM spectrum, the free-streaming solution attenuated to the center show a minor reduction for clouds of up to $\mathcal{N}_{\rm cloud}\sim3 \times10^{22}$~cm$^{-2}$, the self-modulated solution for same columns shows a reduction by an order of magnitude in the sub-relativistic energy range. For the soft ISM spectrum, this trend becomes particularly clear.      

The overall shape of the spectra in Fig.~\ref{fig:spectra} appears similar for the two transport models, with a broad peak shifting to higher energies as $\mathcal{N}_{\rm cloud}$ increases. However, the peak position is determined by different operating mechanisms. For the free-streaming solution the peak is set by the attenuation range. According to Eqs.~(\ref{eq:relation}) and (\ref{L}), the energy where the attenuated solution starts strongly deviating from the ISM spectrum can be estimated from $\mathcal{N}_{\rm cloud}\sim \int_0^EdE'/L(E')\propto E^{1.82}$; the attenuated spectrum at lower energies shows a common scaling behavior $f_{\rm free}(E)\propto 1/L(E)\propto E^{0.82}$ which follows from Eq.~(\ref{eq:ffree}). For the self-modulated solution, the spectrum is reduced for $p<p_{\rm ex}(\mathcal{N}_{\rm cloud})$, which affects much higher energies than the free-streaming attenuation for same $\mathcal{N}_{\rm cloud}$. 

A notable feature of the self-modulated solution is that for $\mathcal{N}_{\rm cloud}> 10^{22}$~cm$^{-2}$ it is peaked at approximately the same energy. This is because the solution of Eq.~(\ref{fmod}) yields $f_{\rm mod}\approx 2S_{\rm mod}(p)/(c\sigma \mathcal{N}_{\rm cloud})$ for relativistic protons (in which case catastrophic losses dominate in the cloud interior), and $f_{\rm mod}\sim pS_{\rm mod}(p)/[L(p) \mathcal{N}_{\rm cloud}]$ at lower energies (continuous losses dominate), which leads to the maximum at $E\approx0.2$~GeV.

Strictly speaking, the approximate solution for the self-modulated spectrum is expected to fail at proton energies well below the peak. This is because the solution (i) neglects the impact of turbulence driven by CR electrons, typically contributing below $\sim10$~MeV \citep[see Fig.~7 in][]{Chernyshov2025}, and (ii) assumes that attenuation of protons in the cloud interior is weak (see Sec.~\ref{SM}). The latter assumption is violated if the flux velocity due to continuous losses, $\sim \mathcal{N}_{\rm cloud}L(p)/p$ becomes comparable to the physical velocity $p/m_p$, i.e., if $\mathcal{N}_{\rm cloud}$ is of the order of the attenuation range $\sim E/L(E)$; for $\mathcal{N}_{\rm cloud}\sim 10^{23}$~cm$^{-2}$, this occurs around $\sim10$~MeV, too. However, such low energies provide negligible contribution to the value of CRIR computed below in Sec.~\ref{CRIR}, and therefore the approximate solution is entirely sufficient for practical applications.

Finally, we note that the self-modulated spectrum around the peak is derived neglecting ionization losses in the turbulent zone. These become important below the loss threshold $p_{\rm loss}$ (see Sec.~\ref{loss_effect}), and therefore the presented results are accurate as long as $p_{\rm loss}$ is located well below the peak. This condition is always satisfied for the hard spectrum, while for the soft spectrum it requires the cloud columns of $\mathcal{N}_{\rm cloud}\gtrsim 10^{21}$~cm$^{-2}$.

\subsection{CRIR}
\label{CRIR}

Hydrogen is in predominantly molecular form for the column densities over $10^{21}$~cm$^{-2}$ \citep{DraineBook2011}, relevant for our analysis, and therefore we compute the CRIR per hydrogen molecule, $\zeta_{\ce{H2}}$. Ionization is primarily caused by CR protons. Using the identity $v\,dp=dE$, we can write it in the following general form:
\begin{equation}
    \zeta_{\ce{H2}}=(1+\phi_{\rm sec})\int \sigma_{\rm ion}(E)\,\bar f_{\rm free}(p)\,dE\,,
    \label{eq:CRIR}
\end{equation}
where $p=p(E)$ is related to the kinetic energy $E$ via Eq.~(\ref{p(E)}), and $\sigma_{\rm ion}(E)$ is the proton-impact ionization cross section. We remind that $\bar f_{\rm free}$ is computed from Eq.~(\ref{eq:<ffree>}) both in the free-streaming and self-modulated regimes, but in the latter case the ISM spectrum $f_0$ entering Eq.~(\ref{eq:ffree}) is replaced with $f_{\rm mod}$ from Eq.~(\ref{fmod}). 

The relative contribution of secondary ionization, $\phi_{\rm sec}$, can be accurately estimated from \citet{Ivlev2021}. As shown in their Figure~3, $\phi_{\rm sec}\approx1$ for their ISM spectrum $\mathscr{L}$ (which is essentially our hard spectrum) and is practically independent of the column density $\mathcal{N}$, while for their spectrum $\mathscr{H}$ the dependence is somewhat steeper at smaller $\mathcal{N}$ (converging to $\phi_{\rm sec}\approx1$ at larger $\mathcal{N}$). Applying the approach of \citet{Ivlev2021} for the extreme case of our soft spectrum, we obtain $\phi_{\rm sec}(\mathcal{N})$ which lies only $\lesssim7\%$ below the curve for spectrum $\mathscr{H}$, with $\phi_{\rm sec}$ increasing from $\approx0.9$ to $\approx1$ in the relevant range of $10^{21}$~cm$^{-2}\lesssim \mathcal{N}\lesssim 10^{23}$~cm$^{-2}$. Based on these results, we conclude that one can always safely assume $\phi_{\rm sec}=1$.

A noticeable contribution to the CRIR is provided by He nuclei: as discussed in Appendix~\ref{app2}, it depends on the transport regime and the shape of the ISM spectrum. For the free-streaming regime, the relative contribution (with respect to the CRIR by protons) is found to be approximately 35\% for the hard spectrum, and 16\% for the soft spectrum; for the self-modulated regime, it is about 40\% in both cases. The results displayed below in Figs.~\ref{fig:zeta1} and \ref{fig:zeta2} take into account these corrections.

Figure~\ref{fig:zeta1} presents the distribution of CRIR in molecular clouds for the column densities $\mathcal{N}\leq \frac12\mathcal{N}_{\rm cloud}$. It shows the results for the hard and soft models of ISM spectrum and the same selected values of $\mathcal{N}_{\rm cloud}$ as in Fig.~\ref{fig:spectra}, illustrating the role of the propagation regime. 

\begin{figure}
    \centering
    \includegraphics[width=\linewidth]{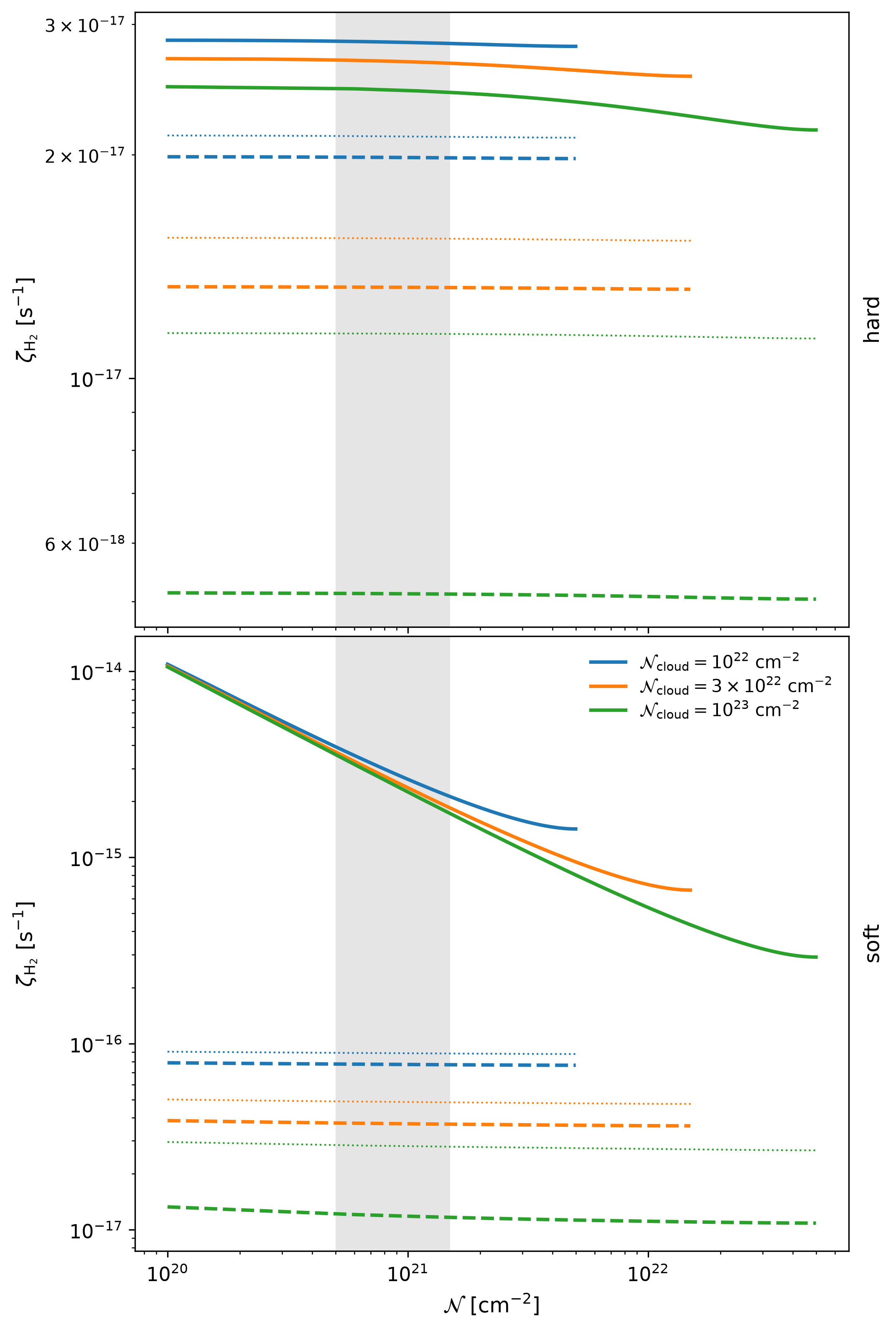}
    \caption{Distribution of the CRIR in a molecular cloud for the three values of $\mathcal{N}_{\rm cloud}$, plotted by the colored curves in the range of $\mathcal{N}\leq \frac12\mathcal{N}_{\rm cloud}$ for the two limiting models of the ISM spectrum (as in Fig.~\ref{fig:spectra}). The solid and dashed curves are for the free-streaming and self-modulated regimes of propagation, respectively. The dotted curves depict the self-modulated results computed for the corresponding effective column $\mathcal{N}_{\rm eff}(\mathcal{N}_{\rm cloud})$ given by Eq.~(\ref{Neff3}). The contribution of He nuclei is included (see Appendix~\ref{app2}). We remind that the self-modulated results are applicable beyond the turbulent zone, whose estimated location at around $\mathcal{N}\sim 10^{21}$~cm$^{-2}$ (depending on the relation between $n$ and $\mathcal{N}$ in the envelope) is indicated by the shadow; the CRIR exhibits a sharp drop from the free-streaming value, occurring across the turbulent zone.}
    \label{fig:zeta1}
\end{figure}

\begin{figure}
    \centering
    \includegraphics[width=\linewidth]{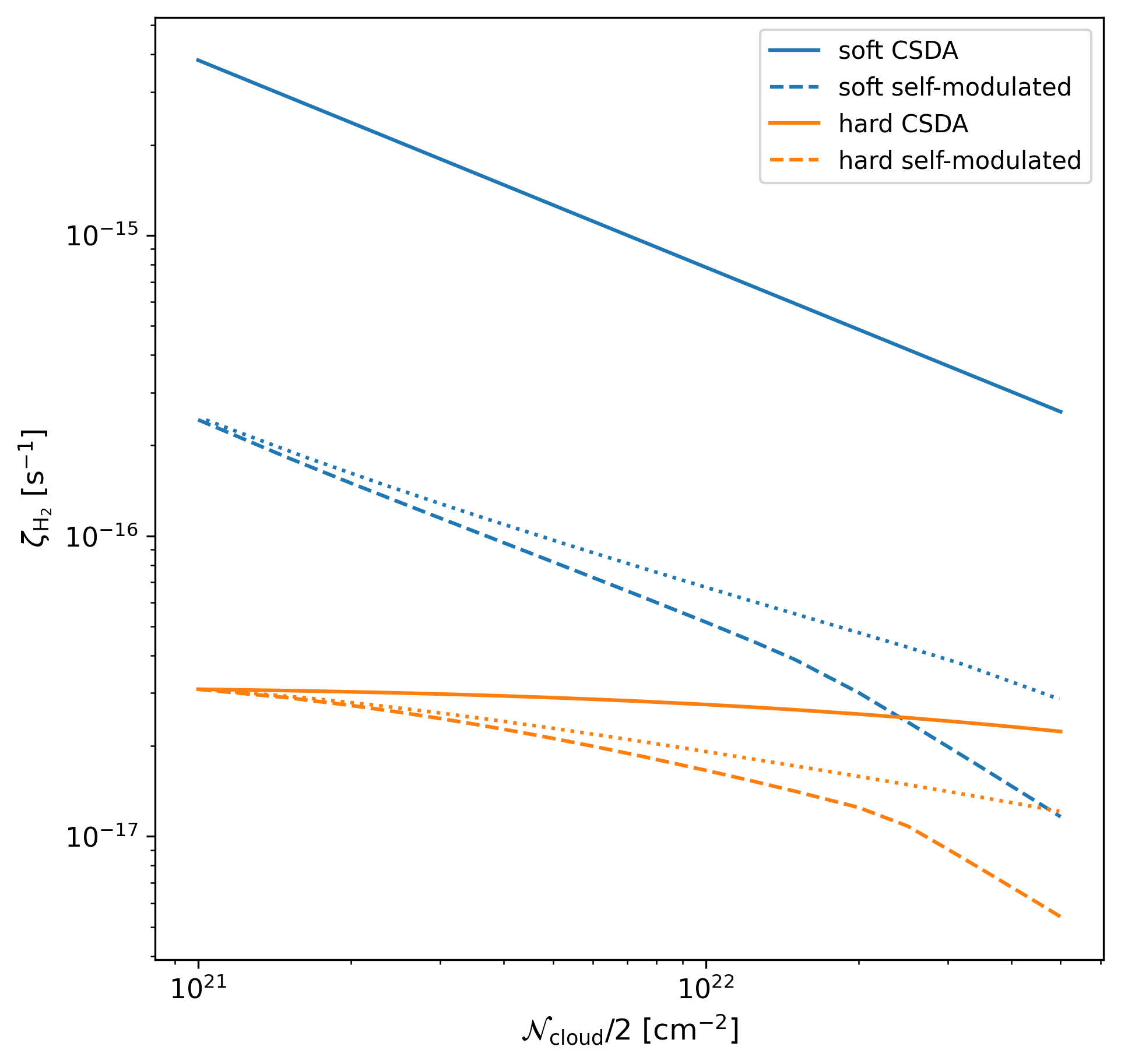}
    \caption{CRIR in the center of a molecular cloud versus half of the total cloud column density, $\frac12\mathcal{N}_{\rm cloud}$. The blue and orange curves represent the soft and hard models of the ISM spectrum, respectively. As in Fig.~\ref{fig:zeta1}, the solid and dashed curves are for the free-streaming and self-modulated regimes of propagation, respectively, the dotted curves show the self-modulated results computed for the corresponding effective column $\mathcal{N}_{\rm eff}(\mathcal{N}_{\rm cloud})$. The contribution of He nuclei is included (see Appendix~\ref{app2}).}
    \label{fig:zeta2}
\end{figure}

The upper panel demonstrates that if the low-energy part of the ISM spectrum is sufficiently hard, the CRIR exhibits insignificant attenuation with $\mathcal{N}$. This is an expected effect, occurring because the integral in Eq.~(\ref{eq:CRIR}) for such spectra is dominated by energies around the break value, $p(E)\sim p_{\rm br}$, still unaffected by attenuation. Self-modulation makes the spectrum even harder, and therefore the resulting dependence on $\mathcal{N}$ becomes practically flat. At the same time, for the self-modulated regime we see that the decreasing dependence of the CRIR on $\mathcal{N}_{\rm cloud}$  steepens rapidly as $\mathcal{N}_{\rm cloud}$ increases. Still, the values of CRIR computed for the two regimes remain comparable.

Attenuation of the CRIR can be quite significant for sufficiently soft ISM spectra, as depicted in the lower panel of Fig.~\ref{fig:zeta1}. In the free-streaming regime, the  dependence of the CRIR on column density for such spectra can be well approximated (away from the cloud center) by $\zeta_{\ce{H2}}(\mathcal{N}) \propto \mathcal{N}^{-0.55(\gamma_0-0.18)}$ \citep{Silsbee2019}, where $\gamma_0=-d\log f_0/d\log E$ is the absolute value of the energy spectral index of $f_0$. On the contrary, in the self-modulated regime the dependence on $\mathcal{N}$ remains almost flat, while the dependence on $\mathcal{N}_{\rm cloud}$ becomes extremely steep, approaching $\propto\mathcal{N}_{\rm cloud}^{-1}$. For all used $\mathcal{N}_{\rm cloud}$, the CRIR in the self-modulated regime is reduced dramatically compared to the free-streaming values.

The impact of the effective cloud column $\mathcal{N}_{\rm eff}$ (see Sec.~\ref{Role}) on the self-modulation results is illustrated in Fig.~\ref{fig:zeta1} by the dotted curves, assuming $\mathcal{N}_{\rm eff}(\mathcal{N}_{\rm cloud})$ by Eq.~(\ref{Neff3}). Since $\mathcal{N}_{\rm eff}< \mathcal{N}_{\rm cloud}$, each self-modulation curve (defined for a given range $\mathcal{N}\leq \frac12 \mathcal{N}_{\rm cloud}$ of the physical columns) moves upward. We see that the predicted difference between the corresponding dashed and dotted curves, practically negligible for $\mathcal{N}_{\rm cloud}\lesssim 3\times10^{22}$~cm$^{-2}$, shows a rapid increase at $\mathcal{N}_{\rm cloud}=10^{23}$~cm$^{-2}$.

The role of the propagation regime of CRs as well as of the assumed model of ISM spectrum is  summarized in Fig.~\ref{fig:zeta2}, showing the CRIR in the cloud center for varying $\mathcal{N}_{\rm cloud}$. To facilitate the direct comparison with Fig.~\ref{fig:zeta1}, the range of cloud columns is limited to $\mathcal{N}_{\rm cloud}\leq 10^{23}$~cm$^{-2}$ and the results are displayed versus $\frac12\mathcal{N}_{\rm cloud}$. For the hard ISM spectrum, the results converge to each other at lower columns; we see practically no attenuation for free-streaming CRs, whereas the self-modulated curve shows a substantial reduction with $\mathcal{N}_{\rm cloud}$, tending to $\propto\mathcal{N}_{\rm cloud}^{-1}$ at higher columns. The opposite extreme limit of soft ISM spectrum leads to dependencies similar for the two regimes at smaller columns (approximately $\propto\mathcal{N}_{\rm cloud}^{-0.67}$), but the CRIR value is a factor of $\approx20$ higher for free-streaming CRs. At larger columns we also observe steepening to a $\propto\mathcal{N}_{\rm cloud}^{-1}$ dependence for self-modulated CRs. The dotted curves illustrate results for the corresponding effective columns, indicating that the field inhomogeneity is expected to become important for $\mathcal{N}_{\rm cloud}\gtrsim3\times 10^{22}$~cm$^{-2}$.

The universal dependence $\propto\mathcal{N}_{\rm cloud}^{-1}$ observed in Fig.~\ref{fig:zeta2} for the self-modulated regime is the direct consequence of similarity seen in Fig.~\ref{fig:spectra} in the shape of $f_{\rm mod}(E)$ at large $\mathcal{N}_{\rm cloud}$: as pointed out in Sec.~\ref{spectra}, the spectrum is then peaked at $E\approx0.2$~GeV and decreases as $\propto\mathcal{N}_{\rm cloud}^{-1}$. Since the integral in Eq.~(\ref{eq:CRIR}) is dominated by energies around the maximum of $f_{\rm mod}(E)$, we obtain the same dependence on $\mathcal{N}_{\rm cloud}$ for the CRIR.

\section{Summary and conclusions}
\label{Conclusions}

In the conventional CSDA framework, free-streaming CRs are gradually attenuated with gas column $\mathcal{N}$ traversed by penetrating particles along a given magnetic field line. The attenuation is accompanied by a smooth change in the spectrum from the ISM shape $f_0(p)$ to the local spectrum $f_{\rm free}(p, \mathcal{N})$. The distinct feature of the self-modulated regime is the presence of relatively narrow turbulent zones generated by CRs themselves on the outskirts of diffuse envelope, as sketched in Fig.~\ref{fig:sketch}: the CR spectrum is sharply reduced from $\approx f_0(p)$ at the outer boundaries to $f_{\rm mod}(p, \mathcal{N}_{\rm cloud})$ at the inner boundaries of the zones. The depth of this modulation is set by the total gas column $\mathcal{N}_{\rm cloud}$, seen by CRs after crossing the entire cloud (and completely dominated by gas in the cloud interior). The subsequent propagation of modulated CRs into the cloud occurs in the free-streaming regime, showing no significant variation with $\mathcal{N}$. 

Hence, the distribution of CRs in a cloud is qualitatively different for the two regimes, such that the contrast between $f_{\rm mod}$ and $f_{\rm free}$ is particularly high in diffuse cloud regions, just behind the inner turbulent boundaries, where $f_{\rm free}$ would still be close to $f_0$. This can lead to drastically different distributions of the CRIR in these regions, especially evident for sufficiently soft spectra of interstellar CRs, as illustrated in Fig.~\ref{fig:zeta1}. We emphasize that the CRIR value in the self-modulated regime is reached through a sharp drop from the free-streaming value, which occurs across the turbulent zone located at around $\mathcal{N}\sim 10^{21}$~cm$^{-2}$. 

Another characteristic signature of self-modulation seen in Fig.~\ref{fig:zeta1} is that the value of the CRIR is nearly constant along individual magnetic field lines, but decreases rapidly with $\mathcal{N}_{\rm cloud}$ in the cloud interior. Therefore, if a CR-induced signal (proportional to the CRIR) could be measured in the plane of the sky along and across the (in-plane) field, we expect the signal normalized to the line-of-sight column to vary much stronger across the field if the self-modulation regime is realized, whereas for free-streaming CRs variations are similar (Makarenko et al. in prep.). 

The magnitude of the effective cloud column $\mathcal{N}_{\rm eff}$ discussed in Appendix~\ref{app1} is the main factor of uncertainty in the self-modulation theory. One cannot confidently assess the accuracy of the mean approximation given by Eq.~(\ref{Neff3}), while the exact Eq.~(\ref{Neff2}) cannot be universally applied due to the lack of knowledge about the actual magnetic field structure in a given dense core. The analysis presented in Appendix~\ref{app1} suggests that one can expect significant reduction of $\mathcal{N}_{\rm eff}$ compared to $\mathcal{N}_{\rm cloud}$ for clouds with $\mathcal{N}_{\rm cloud}\gtrsim 3\times10^{22}$~cm$^{-2}$.

The currently available measurements of the CRIR in diffuse molecular clouds and dense cores \citep{Bovino2020, Sabatini2023, Obolentseva2024, Redaelli2024, Indriolo2026, Bialy2026, Neufeld2026} do not allow us to conclusively identify the transport regime realized in the observed objects. We expect that upcoming JWST observations of nearby dense cores, enabling spatially resolved measurements of the CR-excited \ce{H2} emission \citep{Bialy2026, Neufeld2026} could make it possible to discriminate between the regimes. It is worth noting that, if successful, the impact of such observations will extend far beyond the scope of molecular clouds, as it will help us to constrain properties of low-energy interstellar CRs: according to Fig.~\ref{fig:zeta2}, the free-streaming and self-modulated transport require very different ISM spectra resulting in similar values of the CRIR in a cloud. Therefore, identifying the dominant transport regime will also provide important insights into characteristics of low-energy CR sources in the local galactic environment.

\begin{acknowledgements}
AVI is grateful for support from the Max Planck Society. We thank Shmuel Bialy for useful discussions and suggestions, and the anonymous referee for the constructive comments.
\end{acknowledgements}

\bibliographystyle{aa}
\bibliography{refs}

\begin{appendix}

\section{Calculation of $\mathcal{N}_{\rm eff}$}
\label{app1}

Consider a magnetic field line with the field strength $B(z)$ increasing monotonically from the ISM value $B_0$ to the value $B_{\rm peak}$ at the single peak along the line (i.e., no magnetic pockets). For the sake of simplicity, we assume the gas density distribution to be symmetric with respect to the peak, so that $\mathcal{N}_{\rm cloud}=2\int_{z_{\rm ISM}}^{z_{\rm peak}}n(z)\,dz$.

Now we take into account that $\mu$ in Eq.~(\ref{eq:transport}) is not constant along a field line: it changes with $z$ following conservation of the magnetic invariant $\propto\sin^2\theta/B$, 
\begin{equation}
    \mu(z)=\sqrt{1-\tilde B(z)(1-\mu_i^2)}\,,
    \label{mu}
\end{equation}
where $\mu_i$ is the ISM value and $\tilde B\equiv B/B_0\geq1$. Following the same line of arguments as in the beginning of Sec.~\ref{SM}, we obtain $S_{\rm free}$ in the form of Eq~(\ref{eq:Sfree}) where $\mathcal{N}_{\rm cloud}$ is replaced by the effective value,
\begin{equation}
\begin{split}
    \mathcal{N}_{\rm eff}=&\int_{\mu_{\rm cross}}^1\mu_i\,d\mu_i\int_{z_{\rm ISM}}^{z_{\rm peak}}\frac{2n(z)\,dz}{\sqrt{1-\tilde B(z)(1-\mu_i^2)}}\\
    +&\int_0^{\mu_{\rm cross}}\mu_i\,d\mu_i\int_{z_{\rm ISM}}^{z_{\rm mirr}(\mu_i)}\frac{2n(z)\,dz}{\sqrt{1-\tilde B(z)(1-\mu_i^2)}}\\
    \equiv&~\mathcal{N}_{\rm cross}+\mathcal{N}_{\rm mirr}\,.
\end{split}
\label{Neff}
\end{equation}
CRs entering with initial pitch angles in the range of $\mu_{\rm cross}<\mu_i\leq1$ are able to overcome the peak and therefore cross the whole cloud, while the remaining particles are mirrored back before reaching the peak. According to Eq.~(\ref{mu}), the critical value of $\mu_i$ is 
\begin{equation}
    \mu_{\rm cross}=\sqrt{1-1/\tilde B_{\rm peak}}\,,
\end{equation}
while the mirroring point $z_{\rm mirr}(\mu_i)$ is derived from the condition
\begin{equation}
    \tilde B(z_{\rm mirr})=\frac{1}{1-\mu_i^2}\,.
\end{equation}
Obviously, $z_{\rm mirr}(\mu_i)$ tends to $z_{\rm peak}$ as $\mu_i\to\mu_{\rm cross}$.

We introduce a new variable $\lambda=1-\mu_i^2$, such that $\lambda_{\rm cross}=1/\tilde B_{\rm peak}$, and swap the order of integration in both double integrals of Eq.~(\ref{Neff}). The  limits of integration over $\lambda$ in the resulting inner integrals are from zero to $1/\tilde B_{\rm peak}$ for $\mathcal{N}_{\rm cross}$, and from $1/\tilde B_{\rm peak}$ to $1/\tilde B(z)$ for $\mathcal{N}_{\rm mirr}$. Hence, the two integrals sum up to
\begin{equation}
\begin{split}
    \mathcal{N}_{\rm eff}=&\int_{z_{\rm ISM}}^{z_{\rm peak}} n(z)\,dz\int_0^{1/\tilde B(z)}\frac{d\lambda}{\sqrt{1-\tilde B(z)\lambda}}\\
    =&~2\int_{z_{\rm ISM}}^{z_{\rm peak}}\frac{n(z)\,dz}{\tilde B(z)}\,.
\end{split}
\label{Neff2}
\end{equation}
Equation~(\ref{Neff2}) is a general expression for the effective gas column to be used in Eqs.~(\ref{eq:Sfree}) and (\ref{fmod}) instead of $\mathcal{N}_{\rm cloud}$. This simple formula reflects the fact that the (differential) amount of gas contained within a magnetic flux tube for penetrating CRs is reduced by the ratio of $B(z)/B_0$ \citep{Cesarsky1978}.

\begin{figure}
    \centering
    \includegraphics[width=\linewidth]{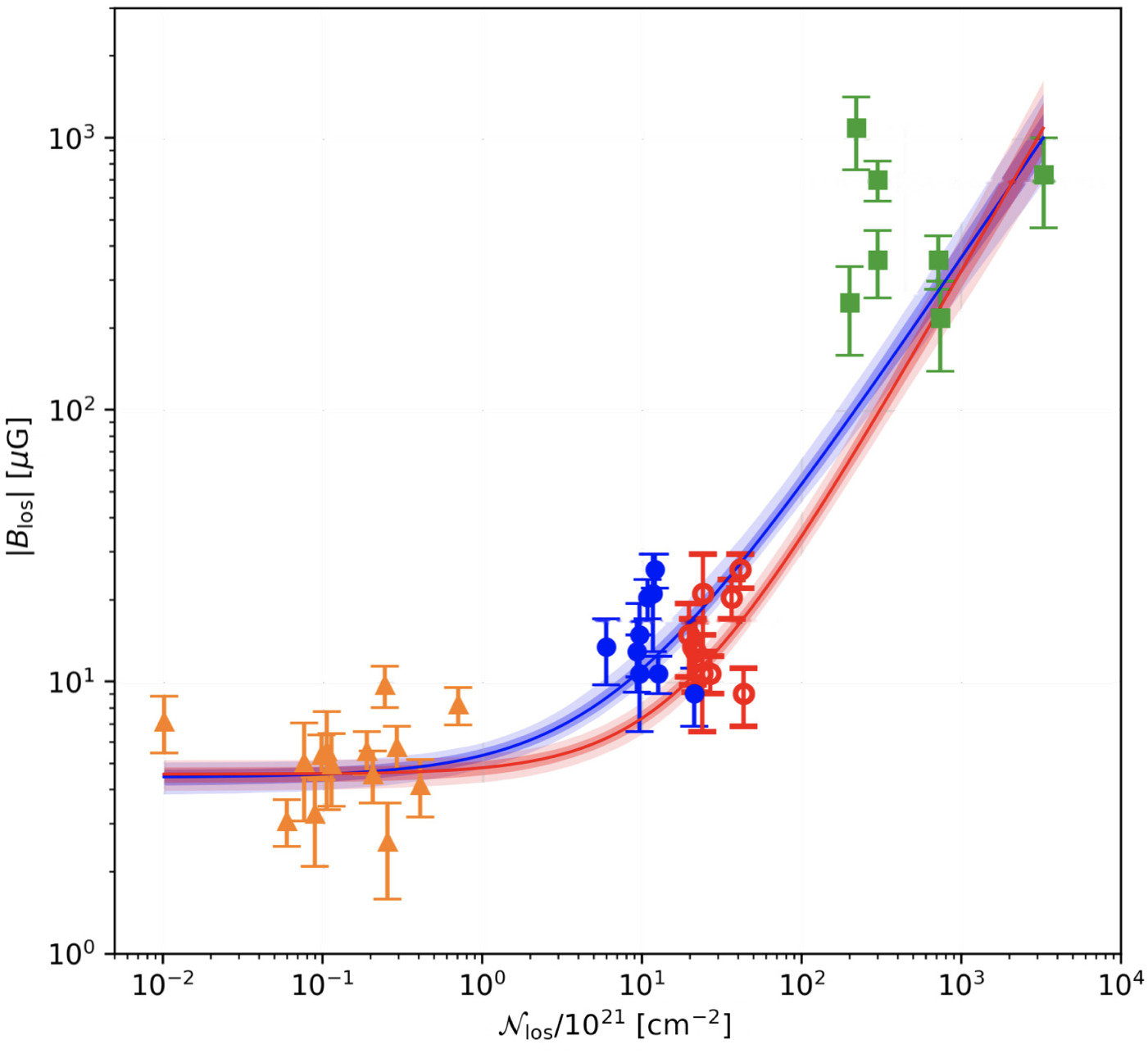}
    \caption{Absolute line-of-sight magnetic-field strength, $|B_{\rm los}|$, as a function of the total hydrogen column density, $\mathcal{N}_{\rm los}$. Orange triangles show HI Zeeman detections from \citet{Heiles2004}; blue and red points show OH detections from \citet{Crutcher2010b}; green squares show CN detections from \citet{Falgarone2008}. The blue points use the values of $\mathcal{N}({\rm H}_2)$ combined with HI4PI values of $\mathcal{N}({\rm HI})$, while red points use $\mathcal{N}_{\rm los}$ derived from {\it Planck} $\tau_{353}$. Solid lines show the best-fitting relations, with the shaded regions indicating the $1\sigma$ and $2\sigma$ confidence intervals.} 
    \label{fig:B vs N}
\end{figure}

The practical use of Eq.~(\ref{Neff2}) is generally inhibited by the lack of reliable information on the local relation between $B$ and $n$ in dense clouds. Instead, we consider the results of Zeeman observations of the line-of-sight magnetic field strength in molecular clouds, $|B_{\rm los}|$, versus the total line-of-sight column density $\mathcal{N}_{\rm los}$ as a representative dependence for the peak values of $B(\mathcal{N})$. 

Figure~\ref{fig:B vs N} combines the observed $|B_{\rm los}|$ with the total line-of-sight column  $\mathcal{N}_{\rm los}$, including Zeeman HI \citep{Heiles2004}, OH \citep{Crutcher2010b}, and CN \citep{Falgarone2008} detections shown with triangles, points, and squares, respectively. For the OH points we use two different estimates of $\mathcal{N}_{\rm los}$. The magnetic-field values are the same Zeeman detections compiled by \citet{Crutcher2010}; the estimate of $\mathcal{N}_{\rm los}$ differs between the blue and red data points. For the blue points, the total hydrogen column density is computed as
\begin{equation*}
\mathcal{N}_{\rm los}=\mathcal{N}({\rm HI})+2\mathcal{N}({\rm H}_2)\,,    
\end{equation*}
where the molecular hydrogen column densities are those reported by \citet{Crutcher2010}, while the atomic contribution is derived from the HI4PI survey \citep{HI4PI2016}. The angular resolution of the HI4PI data is approximately $16'$, and therefore the inferred atomic contribution is averaged over a substantially larger angular scale than that of the individual Zeeman measurements.
As an alternative estimate, the red points show total hydrogen column densities derived from the {\it Planck} 353-GHz dust optical-depth map \citep[$\tau_{353}$,][]{PIPXI2014}. The map has an angular resolution of about $5'$ FWHM and a pixel size of $1.7'$. For each source, we converted the 353-GHz optical depth into $\mathcal{N}_{\rm los}$ \citep[$\tau_{353}/\mathcal{N}_{\rm los} = 1.2 \times 10^{-26}$ cm$^{2}$,][]{Planck2016} and averaged the resulting column density within a circular aperture of radius $3'$, corresponding to approximately nine pixels. 
The dependence of $|B_{\rm los}|$ on $\mathcal{N}_{\rm los}$ was fitted with the empirical relation
\begin{equation}
    |B_{\rm los}|(\mathcal{N}_{\rm los}) =
    B_*\left(1+\frac{\mathcal{N}_{\rm los}}{\mathcal{N}_*}\right)^\kappa .
    \label{eq:Blos_NH_fit}
\end{equation}
The best-fitting parameters for the two estimates of $\mathcal{N}_{\rm los}$ are summarized in Table~\ref{tab:Blos_NH_fit}.

\begin{table}
    \centering
    \caption{Best-fitting parameters of Eq.~(\ref{eq:Blos_NH_fit}) for the two adopted estimates of the total hydrogen column density.}
    \label{tab:Blos_NH_fit}
    \begin{tabular}{lccc}
        \hline
        $\mathcal{N}_{\rm los}$ estimate &
        $B_*$ [$\mu$G] &
        $\mathcal{N}_*$ [$10^{21}\,{\rm cm}^{-2}$] &
        $\kappa$ \\
        \hline
        $\mathcal{N}({\rm H}_2)$ + $\mathcal{N}({\rm HI})$ &
        $4.5 \pm 0.3$ &
        $6.2 \pm 1.4$ &
        $0.86 \pm 0.04$ \\
        {\it Planck} $\tau_{353}$ &
        $4.6 \pm 0.3$ &
        $16.2 \pm 2.7$ &
        $1.03 \pm 0.05$ \\
        \hline
    \end{tabular}
\end{table}

The solid blue and red curves in Fig.~\ref{fig:B vs N} show the corresponding best-fitting relations, while the shaded regions indicate the associated $1\sigma$ and $2\sigma$ confidence intervals. The two approaches yield very similar values of the low-column-density normalization, $B_*\simeq4.5~\mu{\rm G}$, but differ substantially in the characteristic column density $\mathcal{N}_*$. In particular, the {\it Planck}-based estimate shifts the transition toward larger $\mathcal{N}_{\rm los}$ and yields a slightly steeper high-column-density dependence.

Using the ratio $|B_{\rm los}|/B_*$ from Eq.~(\ref{eq:Blos_NH_fit}) as a representative measure of $\tilde B$ versus $\mathcal{N}$ in Eq.~(\ref{Neff2}), we can rewrite the latter as 
\begin{equation}
    \mathcal{N}_{\rm eff}(\mathcal{N})\approx \int_0^{\mathcal{N}_{\rm cloud}}\frac{d\mathcal{N}}{\tilde B(\mathcal{N})}=\frac{\mathcal{N}_*}{1-\kappa}\left[\left(1+\frac{\mathcal{N}_{\rm cloud}}{\mathcal{N}_*}\right)^{1-\kappa}-1\right]\,,
    \label{Neff3}
\end{equation}
which reduces to $\mathcal{N}_{\rm eff}(\mathcal{N})\approx \mathcal{N}_*\ln(1+\mathcal{N}_{\rm cloud}/\mathcal{N}_*)$ for the {\it Planck}-based estimate ($\kappa\approx1$).

\section{Contribution of He nuclei to the CRIR}
\label{app2}

\begin{figure}
    \centering
    \includegraphics[width=\linewidth]{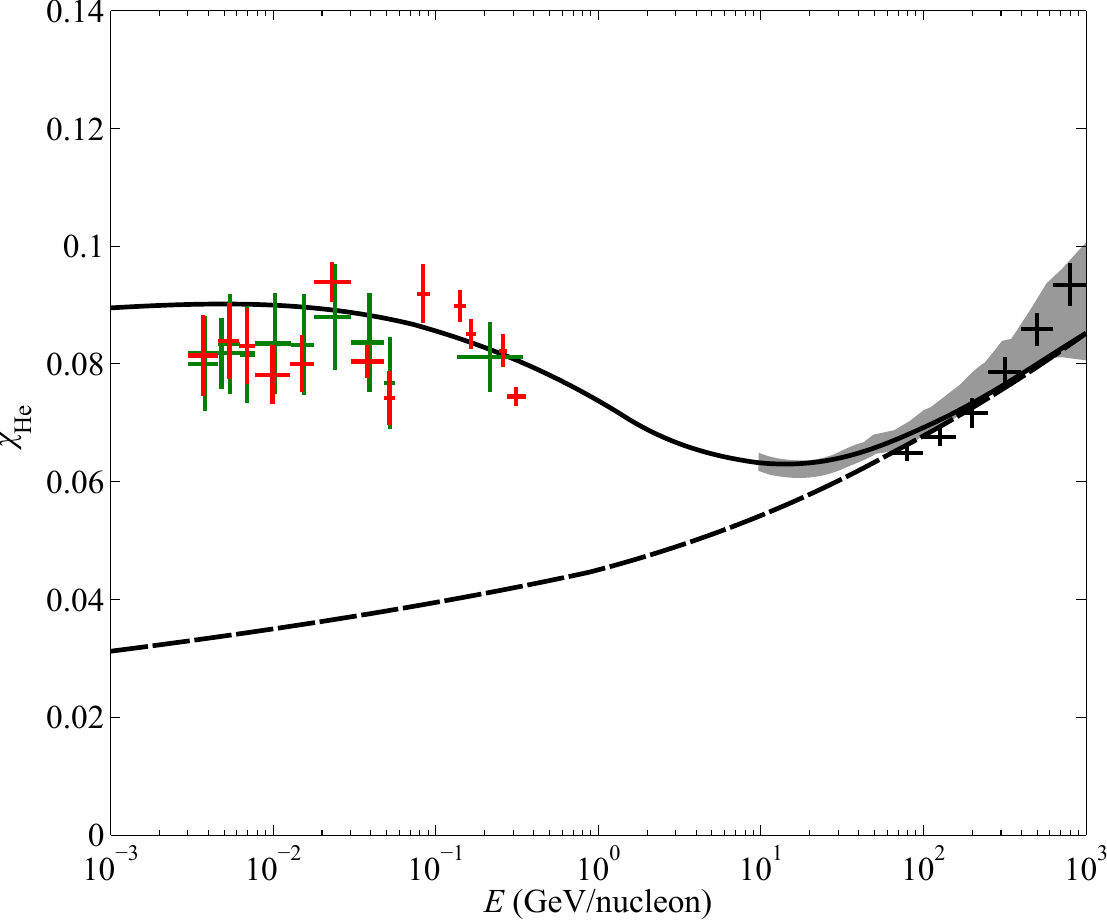}
    \caption{He-to-proton spectrum ratio $\chi_{\rm He}$ versus the kinetic energy per nucleon $E$. The solid and dashed curves are the approximations for the hard and soft ISM spectrum, respectively. The data are from the measurements by Voyager~1 \citep[green crosses, ][]{Cummings2016}, Voyager~2 \citep[red crosses, ][]{Stone2019}, CALET \citep[black crosses, ][]{Adriani2023}, and AMS-02 \citep[dashed area,][]{Aguilar2021}. As the AMS spectra are measured at fixed rigidities, we use a log-log linear interpolation of the He data to plot it versus the kinetic energy. Also, we truncate the AMS data below 10 GeV per nucleon, as it is strongly affected by solar modulation.}
    \label{fig:he2p}
\end{figure}

We use the helium-to-proton spectrum ratio derived from the Voyager measurements \citep{Cummings2016, Stone2019} at lower energies, and from CALET \citep{Adriani2023} and AMS-02 \citep{Aguilar2021} measurements at higher energies. The two data sets are plotted in Fig.~\ref{fig:he2p} versus the kinetic energy per nucleon (also denoted by $E$ for simplicity). Interpolating the data at intermediate energies, we obtain $j_{\rm He}(E)/j_p(E) \equiv \chi_{\rm He}(E)$ for the hard ISM spectrum (solid line), while for the soft spectrum we extrapolate the high-energy asymptote of the AMS-02 data to lower energies (dashed line). The dependence can be approximated by  
\begin{equation}
    \chi_{\rm He} \approx 0.06\left(1+\frac{R_{\rm He}}{3~\mbox{GV}}\right)^{-0.1}+0.07\left(\frac{R_{\rm He}} {280~\mbox{GV}}\right)^{0.1} \,,
    \label{eq:he2p}
\end{equation}
where $R_{\rm He}=pc/2e$ is the rigidity of He nuclei, related to $E$ via
\begin{equation*}
    R_{\rm He}(E)=2\sqrt{E_{\rm GeV}(E_{\rm GeV}+1.876)}~{\rm GV}\,.
\end{equation*}
The dashed line in Fig.~\ref{fig:he2p} is described by the second term in Eq.~(\ref{eq:he2p}).

The contribution of He nuclei to the CRIR is obtained from Eq.~(\ref{eq:CRIR}) by substituting the corresponding ionization cross section and spectrum. The cross section $\sigma_{\rm ion}(E)$ and, similarly, the energy loss function $L(E)$ are universal functions of the kinetic energy per nucleon, multiplied by the squared atomic number $Z^2$. This implies that $\sigma_{\rm ion}(E)$ for He nuclei is 4 times that for protons, and attenuation of their energy spectrum is identical to that of protons. 

Hence, both in the free-streaming and self-modulated regimes the local energy spectrum of He nuclei, $\bar j_{\rm free,\,He}(E)$ is derived from Eqs.~(\ref{eq:ffree})--(\ref{eq:<ffree>}) by replacing $j_0$ with $\chi_{\rm He}j_0$. Then, replacing $\bar f_{\rm free}(p)$ in Eq.~(\ref{eq:CRIR}) with the result and multiplying it by 4, we obtain the He contribution to the CRIR. For the free-streaming regime, the relative contribution is approximately 35\% for the hard spectrum, and 16\% for the soft spectrum. This difference basically reflects the difference in $\chi_{\rm He}(E)$ at energies relevant for ionization ($\approx0.09$ for the hard spectrum and $\approx0.04$ for the soft spectrum, see Fig.~\ref{fig:he2p}). 

For the self-modulated regime, it is rigidity rather than energy per nucleon that determines modulation of CRs in the turbulent zone. As shown in \citet{Chernyshov2024}, heavier nuclei do not contribute to the wave excitation at energies below $\sim1$~GeV per nucleon, relevant to ionization. Therefore, He nuclei are passive CR species whose diffusive transport is governed by proton-generated turbulence. Their modulated spectrum $f_{\rm mod}$ can be obtained from the analytical solution derived in Appendix~A of \citet{Chernyshov2024}: $f_{\rm mod}(p)$ is given by Eq.~(A1) therein, with $\eta$ from Eq.~(A3) taken at the inner boundary of the turbulent zone, i.e., at $n=n_2(p)$ from their Eq.~(22). Bearing in mind that the solution in \citet{Chernyshov2024} is derived for ultra-relativistic CRs, and that the diffusion coefficients of protons and heavier nuclei are generally related via $D/v=D_Z/v_Z$, we need to multiply the right-hand side in their Eq.~(A3) by the velocity ratio $v/v_{\rm He}$. The latter can be expressed in terms of He rigidity,
\begin{equation*}
    \frac{v}{v_{\rm He}}=\sqrt{\frac{(R_{\rm He}/0.938~{\rm GV})^2+1}{(R_{\rm He}/0.938~{\rm GV})^2+4}}\,,
\end{equation*}
Using the resulting solution $f_{\rm mod}(p)$, we found that the contribution of He nuclei to the CRIR is about 40\% both for the hard and soft ISM spectra, remaining approximately constant up to $\mathcal{N}=3\times 10^{22}$~cm$^{-2}$ and decreasing at higher column densities. Taking into account that self-modulation in dense cores is actually controlled by the effective column $\mathcal{N}_{\rm eff}$ (see Sec.~\ref{Role} and Appendix~\ref{app1}), we conclude that the contribution can be reasonably considered constant for clouds with $\mathcal{N}_{\rm cloud}$ of up to a few times $10^{23}$~cm$^{-2}$.

\end{appendix}

\end{document}